\documentclass[conference]{IEEEtran}
\IEEEoverridecommandlockouts
\usepackage[T1]{fontenc}
\usepackage{amsmath,amssymb}
\usepackage{array}
\usepackage{listings}
\usepackage{xcolor}
\usepackage{tikz}
\usetikzlibrary{arrows.meta}
\usepackage[hidelinks]{hyperref}
\newcommand{\api}[1]{\nolinkurl{#1}}
\title{LeanInfoTheory: A Lean 4 Library\\for Information Theory}
\author{Serhat Emre Coban\thanks{The author is with the Mathematics of
Information Laboratory, School of Computer and Communication Sciences,
\'Ecole polytechnique f\'ed\'erale de Lausanne (EPFL), Switzerland
(\href{mailto:serhat.coban@epfl.ch}{serhat.coban@epfl.ch}).
The author's research is supported by the Swiss National Science
Foundation under grant no.~211337.}}

\begin{document}
\maketitle
\thispagestyle{plain}

\begin{abstract}
We present LeanInfoTheory, a Lean~4 library providing a reusable
information-theoretic layer above mathlib, with current coverage
of finite discrete information theory. Checking a formal proof
does not by itself establish that its statement and definitions
express the intended mathematics. Once the mathematical meaning
of shared definitions and theorem statements has been reviewed,
subsequent papers can reuse that review. This can reduce repeated
checking of shared foundations.
We explain the library's interfaces for joint distributions and
random variables, semantic bridges between equivalent
formulations, support-sensitive theorem statements, and
interoperability with other information-theory formalizations
through worked examples. We present case studies of Shannon's
paper~\cite{shannon} and a recent paper~\cite{pfrpaper} to show how
library results are reused and how downstream needs can guide
library development.
Our longer-term goal is to help establish
a community-maintained information-theory library (not necessarily
LeanInfoTheory) whose coverage and interfaces develop through use,
with LeanInfoTheory serving
as a starting point.
\end{abstract}

\section{Introduction}
When we formalize an information-theory paper, which proof
steps can we reuse, and which must we supply ourselves?
LeanInfoTheory is a finite discrete information theory library
in Lean~4, built on mathlib's probability mass
functions~\cite{mathlib}. For example, it provides definitions
of entropy and mutual information together with lemmas about
sources, channels, and codes that can be applied individually
in a new proof. \textbf{Our goal is to provide a reusable
foundation for formalizing information-theory research.}

In fixed-length source coding, for example, two lemmas in
LeanInfoTheory v0.3.0~\cite{lit03} identify the minimum number
of messages needed for a positive target success probability
with the size of a smallest set of source words whose total
probability is at least that target. For a new source model, any bound
on how the minimum set size in Shannon's covering problem~\cite{shannon}
grows with blocklength carries over to the minimum number of messages.

A researcher can formalize a paper directly on mathlib, including
with AI assistance. If each project introduces its own
information-theoretic definitions and supporting results,
however, \textbf{their relation to the intended mathematics must be
examined in each development.} Lean checks that a proof
establishes its formal statement; the reader must still check
that the statement, its definitions, and its assumptions express
the claim in the paper. \textbf{Shared definitions and theorem
statements make part of this mathematical review reusable.}

\begin{figure*}[t]
\centering
\begin{tikzpicture}[
  x=1cm,y=1cm,
  font=\fontsize{9}{10.8}\selectfont,
  box/.style={draw=black!55,line width=.45pt,rounded corners=1.5pt,
    fill=white,align=center,inner sep=4pt,minimum height=.78cm,
    text width=3.55cm},
  layer/.style={anchor=west,align=left,text width=3.45cm,inner sep=0pt},
  dependency/.style={-{Stealth[length=1.7mm,width=1.2mm]},
    draw=black!65,line width=.55pt}
]
  \fill[black!3] (0,.60) rectangle (17.8,-.60);
  \fill[black!3] (0,-1.00) rectangle (17.8,-2.10);
  \fill[black!6] (0,-2.55) rectangle (17.8,-3.65);
  \fill[black!5] (0,-4.10) rectangle (17.8,-5.20);

  \node[layer] at (.22,0)
    {\textbf{1\quad Paper result}\\Main theorem};
  \node[layer] at (.22,-1.55)
    {\textbf{2\quad Paper-specific work}\\Definitions and lemmas};
  \node[layer] at (.22,-3.10)
    {\textbf{3\quad LeanInfoTheory}\\Info theory foundations};
  \node[layer] at (.22,-4.65)
    {\textbf{4\quad mathlib}\\Mathematical foundations};

  \node[box,text width=5.4cm] (main) at (10.75,0)
    {Main theorem of a paper};

  \node[box] (definitions) at (6.25,-1.55)
    {Paper-specific\\definitions};
  \node[box] (lemmas) at (10.75,-1.55)
    {Intermediate\\lemmas};
  \node[box] (estimates) at (15.25,-1.55)
    {Problem-specific\\estimates};

  \node[box] (entropy) at (6.25,-3.10)
    {Entropy and\\chain rules};
  \node[box] (independence) at (10.75,-3.10)
    {Independence and\\mutual information};
  \node[box] (channels) at (15.25,-3.10)
    {Channels and\\support facts};

  \node[box,text width=12.55cm] (mathlib) at (10.75,-4.65)
    {PMFs\qquad $\cdot$\qquad finite sums\qquad $\cdot$\qquad
     real analysis\qquad $\cdot$\qquad finite types};

  \draw[dependency] (main.south) -- (definitions.north);
  \draw[dependency] (main.south) -- (lemmas.north);
  \draw[dependency] (main.south) -- (estimates.north);
  \draw[dependency] (definitions.south) -- (entropy.north);
  \draw[dependency] (lemmas.south) -- (independence.north);
  \draw[dependency] (estimates.south) -- (channels.north);
  \draw[dependency] (entropy.south) -- (mathlib.north -| entropy.south);
  \draw[dependency] (independence.south) -- (mathlib.north);
  \draw[dependency] (channels.south) -- (mathlib.north -| channels.south);
\end{tikzpicture}%
\caption{Conceptual schematic of dependencies in an information-theory formalization.
Arrows point from a statement or definition to mathematics it uses.
The upper layers contain the paper-specific work; LeanInfoTheory
provides a reusable information-theory layer above mathlib.
Actual dependencies can share nodes and cross layers.
Reusing a reviewed interface helps the human interpretation of the
formalization; all layers remain part of the checked proof.}
\label{fig:reuse-layers}
\end{figure*}
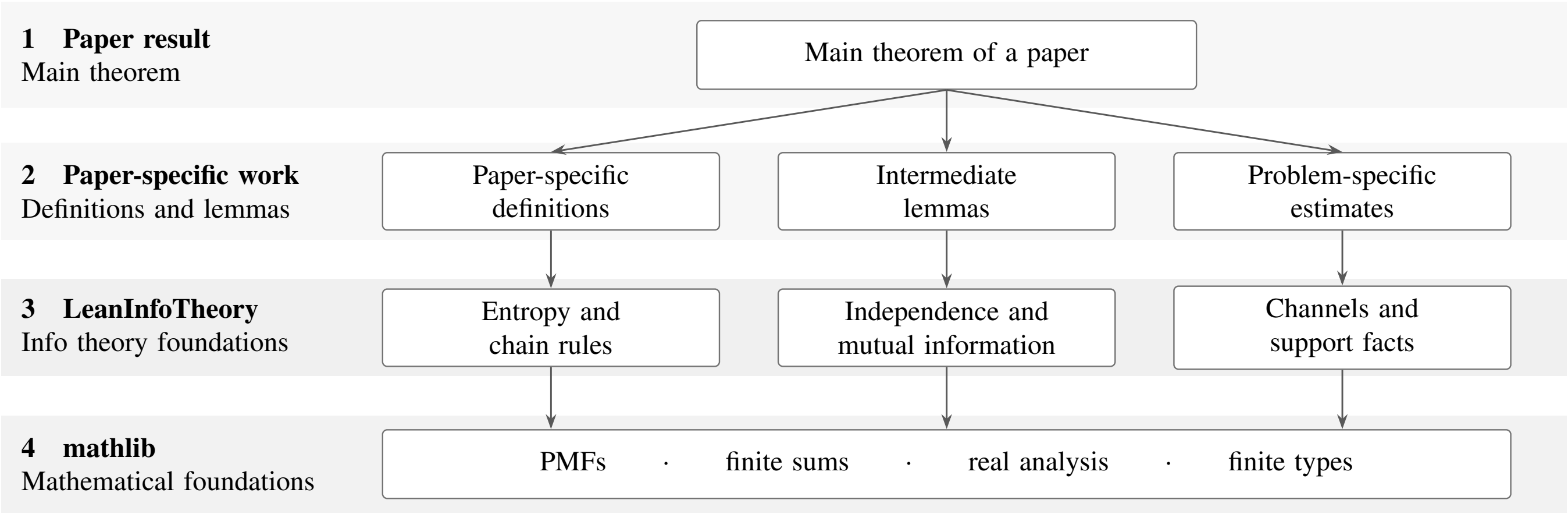

Figure~\ref{fig:reuse-layers} illustrates four conceptual layers.
The paper's main theorem is in the first layer; its specific
definitions and lemmas are in the second. These depend on
information-theoretic definitions and results in the third
layer, which in turn use general mathematics from mathlib in
the fourth. When the third layer is rebuilt locally, it adds
to the mathematics a reader must interpret for that paper.
\textbf{An established community library could make this layer familiar
and jointly reviewed}, as mathlib already does for the underlying
mathematics. \textbf{LeanInfoTheory is intended to supply such a third
layer.} Readers could then concentrate on the first two layers
and on whether their use of the shared results matches the
model, distribution, and hypotheses. The full formal dependency
chain remains subject to Lean's proof checking.

We can also reuse a theorem from another Lean
project once we show how its definitions correspond to
LeanInfoTheory's definitions. We call this ability
\emph{interoperability} and examine it in detail below.
For example, in Section~\ref{sec:interoperability}, we apply the
KL--entropy theorem from the rate-distortion
formalization~\cite{yanrd} directly to LeanInfoTheory's mutual
information because the two entropy expressions unfold to the
same finite sums.

Making this reuse practical also requires suitable interfaces.
LeanInfoTheory supports both joint distributions and random
variables on a common probability space. Semantic bridge
theorems connect equivalent formulations of information
measures, so a proof can use the expression suited to its next
step. Support-sensitive statements distinguish conditions on
values of positive probability from conditions on the entire
alphabet. We explain these choices through worked examples,
showing both the mathematics and the corresponding Lean proofs.

Our first case study illustrates how LeanInfoTheory's
source and channel coding theorems can be used together in a formalization
of selected results from Shannon's 1948 paper~\cite{shannon,shannonartifact}.
To examine reuse in a research proof, we formalized results
from our ISIT~2026 paper \emph{On Perfect Functional
Representations}~\cite{pfrpaper} using LeanInfoTheory v0.1.0
without modification~\cite{lit01,pfrartifact}. The implementation
uses 96 distinct declarations from that release~\cite{pfraudit}.
We show where library results enter the proof and how we corrected
an unpublished argument for a lemma that remains valid.
A local independence argument also motivated
a reusable theorem added in v0.2.0~\cite{lit02}.

Building a common foundation requires selecting what it should
contain. Formalizing textbooks and research papers can be
valuable, \textbf{but incorporating every complete development into
one library would also bring in specialized definitions,
local proof machinery, and dependencies with little use
elsewhere.} These additions can increase maintenance,
documentation, compatibility, and import costs.
\textbf{A shared library should grow through reusable
mathematics and well-designed interfaces.} Mathlib provides
a useful model: its contribution guidance considers
maintainability and standalone projects, while its review
criteria address API integration and unnecessary
imports~\cite{mathlibscope}. A complete paper can remain a
separate project while its broadly useful definitions and
results become part of the common foundation.
\textbf{Use in formalizations should guide these choices.}

\textbf{Our longer-term aim is to help establish an information-theory
library shaped by its community.} We envisage a model in which
anyone can propose contributions and a volunteer group with
experience in Lean reviews and maintains the shared library.
\textbf{LeanInfoTheory is intended as a starting point for
this community effort.} The eventual community library could
grow from LeanInfoTheory or develop separately, drawing on its
definitions, results, and experience. It need not retain this
project's name or organization. This is an ambition for future
collaboration; the present examples and case studies provide initial
evidence about useful interfaces and reusable mathematics.

After the related work in Section~II,
Sections~\ref{sec:representing}--\ref{sec:support} explain the
representation interfaces, semantic bridges, and support
conditions through examples. Section~\ref{sec:case-studies}
examines research reuse, and Section~\ref{sec:interoperability}
compares the mutual-information definitions used in three Lean formalizations.
Sections~\ref{sec:development} and~\ref{sec:coverage} discuss
development through use and the current mathematical coverage.
The examples in Sections~\ref{sec:representing}--\ref{sec:support}
use v0.3.0. We report the dependency used by each case study separately.

\section{Related Work}

We discuss two aspects of related work. First, earlier formalizations
of information theory provide a precedent for reusable foundations
and help motivate a library in Lean. Second, independent Lean
developments raise the question of how their definitions and results
can be used together.

\subsection{Infotheo and the Motivation for a Lean Library}

Formal verification of information theory predates LeanInfoTheory.
Affeldt, Hagiwara, and S\'enizergues formalized Shannon's source
and channel coding theorems in Coq, now Rocq, including direct
and converse results for finite memoryless sources and
channels~\cite{infotheo}. Their work forms part of Infotheo, a
library for discrete probability, information theory, and linear
error-correcting codes in the Mathematical Components ecosystem.
It demonstrates the value of developing probability distributions,
information measures, and coding arguments as a shared foundation.

A library in Lean makes such a foundation available to researchers
working with mathlib. For example, a coding argument can combine
information measures with finite combinatorics for counting codewords
and real analysis for asymptotic estimates, all within the same
formalization. Shared definitions also allow results from different
Lean projects to enter a common proof. LeanInfoTheory aims to
provide the information-theoretic part of this foundation.

This motivation is reinforced by Lean's growing mathematical
community. A June~2026 overview by the Lean FRO reported more than
270,000 mathlib theorems and over 750 contributors~\cite{leanecosystem}.
Recent research artifacts include the September~2026 release of a
Lean formalization accompanying OpenAI's results on finite-time
blowup for the Navier--Stokes equations with smooth external
forcing~\cite{navierstokes}, and Alp\"oge's November~2026 Lean
proof of the Riemann hypothesis~\cite{alpogerh}. The latter's statement and proof
were certified by the Lean FRO and Mathlib Initiative following
independent checks~\cite{riemannlean}. These developments illustrate
the use of Lean for substantial research proofs and the value of
a mathematical foundation that can be shared across projects.

\subsection{Related Developments in Lean}

Within Lean, the formalization of the polynomial Freiman--Ruzsa
conjecture developed Shannon entropy inequalities for use in
additive combinatorics~\cite{entropicpfr}. Two further developments
are particularly relevant to information theory.

Chen \emph{et al.} provide a Lean formalization of their proof
of the most informative Boolean function, or Courtade--Kumar,
conjecture~\cite{ckpaper,ck}. It bounds the mutual information
between a Boolean function of a uniform binary vector and a
noisy copy obtained through independent binary symmetric channels.
The formalization uses explicit
finite joint masses and measures entropy and mutual information
in bits.

Yan \emph{et al.} formalize finite-alphabet rate-distortion
theory, including direct and converse coding theorems and
optimization over test channels~\cite{yanrd,rd}. Their development
uses mathlib probability mass functions and natural logarithms.
It defines mutual information through Kullback--Leibler divergence
in the extended nonnegative reals and proves an entropy
characterization.

The cited Courtade--Kumar and rate-distortion developments build
on mathlib and introduce their own information measures, without
depending on LeanInfoTheory. This motivates \emph{interoperability}:
proving that representations and definitions in independent
developments describe the same mathematical objects and quantities.
Such equalities allow a theorem expressed through one interface
to be reused through another, after matching the underlying
distributions, units, types, and theorem hypotheses. These
connections extend the role of the semantic bridges in
Section~\ref{sec:bridges} to definitions from other projects.

In Section~\ref{sec:interoperability} we use LeanInfoTheory's
mutual information to compare the two projects' definitions.
We then apply both equivalences to the same joint distribution.

\section{Representing Information-Theoretic Problems in Lean}\label{sec:representing}

A paper may specify the joint distribution of $X$ and $Y$ or define them as
measurements of a common random outcome. We write $I(X;Y)$ in either
case. So, how can one express an
information-theoretic problem using LeanInfoTheory?

LeanInfoTheory's application programming interface (API) has two
levels for information measures. Consider mutual information, for
example. Given a joint distribution $Q$, we write
\texttt{mutualInfo Q}. At the random-variable
level, \texttt{mutualInfoOf p X Y} takes a source distribution $p$ and two maps
$X$ and $Y$ on a common outcome space. It forms their joint distribution
internally.

The next step in a proof can guide this choice. When a function $f$ processes
an observation $Y$, we can work directly with the joint distribution
and track the mass sent from $(x,y)$ to $(x,f(y))$. With the random-variable
API, the new observation is the composition $f\circ Y$. We illustrate
both approaches by proving the same inequality.

Suppose a receiver observes two bits $U$ and $V$ to learn about a
finite-valued signal $X$. The receiver stores only $U$.
Can the stored bit carry more information about $X$ than the pair
$(U,V)$? The claim we want to formalize is
\begin{equation}\label{eq:discard}
 I(X;U) \leq I\bigl(X;(U,V)\bigr).
\end{equation}
Here the function applied to the observation is the projection
$(u,v)\mapsto u$. Both proofs of~\eqref{eq:discard} use the following
declarations from LeanInfoTheory v0.3.0~\cite{lit03}.
\begin{lstlisting}
import LeanInfoTheory.Shannon
open LeanInfoTheory.Shannon

variable {A S : Type} [Fintype A]
\end{lstlisting}
Here \texttt{A} is the alphabet of $X$. The assumption
\texttt{[Fintype A]} makes its elements available for finite sums.
The two bits take values in Lean's two-element type \texttt{Bool}.

\subsection{The Joint Distribution API}
Write $Q$ for the joint distribution of $(X,(U,V))$. In Lean it has type
\texttt{PMF (A $\times$ (Bool $\times$ Bool))}, with the bits grouped
as a single observation of $X$. The right-hand side
of~\eqref{eq:discard} is \texttt{mutualInfo Q}. Any table of
nonnegative masses summing to one defines such a distribution. The left-hand side uses the marginal $Q_{XU}(x,u)=\sum_v Q(x,(u,v))$. We obtain
it by applying \texttt{Q.map} to the projection
$(x,(u,v))\mapsto(x,u)$. If the model gives an input distribution
$p_X$ and a channel $W$ for the bit pair given $X$, the same
argument starts from \api{PMF.channelJoint} applied to $p_X$ and $W$.

\begin{lstlisting}
example (Q : PMF (A × (Bool × Bool))) :
    mutualInfo (Q.map fun z => (z.1, z.2.1)) ≤
      mutualInfo Q :=
  mutualInfo_map_snd_le Q Prod.fst
\end{lstlisting}
The theorem on the last line is data processing for a deterministic
map of the second component of a joint distribution. We supply $Q$
and the map \texttt{Prod.fst}, which sends the observation $(u,v)$
to $u$. The theorem applies to any joint distribution of these variables,
including one in which the two bits are dependent.

\subsection{The Random-Variable API}
Let $p$ be a distribution on outcomes $s\in\mathcal S$, with maps $X$, $U$,
and $V$ as in the receiver model. The information in the stored bit
is \texttt{mutualInfoOf p X U}. For the full observation the API forms
$Q$ by pushing $p$ forward under $s\mapsto(X(s),(U(s),V(s)))$.
Thus the right-hand side below is exactly \texttt{mutualInfo Q}
from the first proof.

\begin{lstlisting}
example (p : PMF S) (X : S → A)
    (U V : S → Bool) :
    mutualInfoOf p X U ≤
      mutualInfoOf p X (fun s => (U s, V s)) :=
  mutualInfoOf_comp_right_le p X
    (fun s => (U s, V s)) Prod.fst
\end{lstlisting}
Here the data-processing theorem applies directly to the observation
map $s\mapsto(U(s),V(s))$ and the projection onto its first
coordinate. Only the alphabets of the signal and the observations
must be finite. The outcome space $\mathcal S$ can be any type
carrying the specified PMF.

For a given joint distribution, the two APIs yield the same mutual
information. A further choice concerns the expression used in a
proof. One may write $I(X;Y)=H(X)-H(X\mid Y)$ as the difference
between entropy and conditional entropy, or use
$I(X;Y)=D(P_{XY}\,\|\,P_X\otimes P_Y)$, the Kullback--Leibler
divergence between the joint distribution and the product of its
marginal distributions.

\section{Semantic Bridges between Equivalent Definitions}\label{sec:bridges}

Information theorists often move between equivalent descriptions of
a quantity as a proof develops. For example, we may think of mutual information
as a reduction in uncertainty at one step and as a divergence at the
next, using the same notation $I(X;Y)$ throughout. Conditional entropy
has a similar flexibility as well. An entropy difference is convenient for
rearranging a chain rule, while an average over conditional
distributions is convenient for studying what happens after an
observation. In a paper, we often make these transitions without
writing down the equality that justifies them.

To make such transitions available in Lean, LeanInfoTheory chooses
one expression as the definition and proves its equality with other
characterizations. We call these results \emph{semantic bridge
theorems}. A proof can use a bridge to rewrite the defined quantity
in the form needed for its next step. Once the equality has been
proved, it can also be used by proof automation.

The library provides semantic bridges for entropy, conditional
entropy, mutual information, conditional mutual information,
Kullback--Leibler divergence, and conditional Kullback--Leibler
divergence. It also provides equivalent characterizations of
independence, conditional independence, Markov chains, and sufficient
statistics~\cite{lit03}.

We examine how a semantic bridge is stated and used through the
example of conditional entropy. Starting from its definition, we
apply a bridge theorem to obtain another expression and use that
expression in a proof of nonnegativity.

\subsection{From an Entropy Difference to an Average}
Let $X$ and $Y$ have finite alphabets and joint distribution $Q$,
with $Y$-marginal $P_Y$.
LeanInfoTheory defines their conditional entropy by
\begin{equation}\label{eq:cond-difference}
 H(X\mid Y)=H(X,Y)-H(Y).
\end{equation}
In Lean this quantity is \texttt{condEntropy Q}, and
\texttt{sndMarginal Q} is the distribution of $Y$. The chain rule
$H(X,Y)=H(Y)+H(X\mid Y)$ follows by algebraic rearrangement.

The interpretation in terms of observing $Y$ uses a different
expression. For each $y$ with $P_Y(y)>0$, form the conditional
distribution $P_{X\mid Y=y}$ and take its entropy. Averaging over
the observation gives
\begin{equation}\label{eq:cond-average}
 H(X\mid Y)=
 \sum_{\substack{y\\P_Y(y)>0}} P_Y(y)\,H(P_{X\mid Y=y}).
\end{equation}
The library proves~\eqref{eq:cond-average} from the
definition~\eqref{eq:cond-difference}~\cite{lit03}. A proof can
therefore use the average while continuing to refer to the same
\texttt{condEntropy Q}.

The Lean statement sums over all $y$. Its term
\texttt{condEntropyFstGivenSnd Q y} is the entropy of the conditional
distribution when $P_Y(y)>0$ and is defined to be zero when
$P_Y(y)=0$. Thus the zero-probability values contribute zero to
the sum. This convention lets the theorem apply without requiring
every element of the alphabet of $Y$ to have positive probability.

\subsection{Using the Bridge in a Proof}
Consider the claim $H(X\mid Y)\geq0$. From the entropy-difference
expression, we would need to establish $H(X,Y)\geq H(Y)$.
After rewriting by~\eqref{eq:cond-average}, each summand is a
product of a nonnegative probability and the nonnegative entropy
of a distribution. Summing these terms proves the claim.

The following proof shows this use of the bridge. It reproduces
the argument used for \texttt{condEntropy\_nonneg} in
LeanInfoTheory v0.3.0~\cite{lit03}.
\begin{lstlisting}[basicstyle=\ttfamily\scriptsize]
import LeanInfoTheory.Shannon.SemanticBridge.Theorems
open LeanInfoTheory.Shannon

example {A B : Type} [Fintype A] [Fintype B]
    (Q : PMF (A × B)) : 0 ≤ condEntropy Q := by
  rw [
  condEntropy_eq_sum_sndMarginal_mul_condEntropyFstGivenSnd]
  exact Finset.sum_nonneg fun y _ =>
    mul_nonneg (PMF.toReal_nonneg (sndMarginal Q) y)
      (condEntropyFstGivenSnd_nonneg Q y)
\end{lstlisting}
The \texttt{rw} step replaces conditional entropy by the weighted
sum. The remaining lines apply nonnegativity of a finite sum,
of each probability, and of each conditional entropy.
A later proof can invoke \texttt{condEntropy\_nonneg} directly.

A proof using random variables can apply the same bridge to their
induced joint distribution. Either API in
Section~\ref{sec:representing} can therefore be used with the
expression suited to the proof.

\section{Assumptions and Support in Information-Theoretic Statements}\label{sec:support}

To use a library theorem, we must check that its assumptions hold
in our model and that its conclusion is what our argument needs.
LeanInfoTheory is designed to support this check by making the
scope of its hypotheses and conclusions explicit. Its
support-sensitive statements distinguish conditions on the support
of a distribution from conditions on the entire alphabet. This
distinction helps avoid imposing unnecessary conditions on
zero-probability values.

For example, a proof may compute the joint distribution of a
channel input and output and then use it to identify the channel.
Does this determine the output distribution for every input,
including inputs that occur with probability zero?
This example illustrates how LeanInfoTheory uses support conditions
to state what can be concluded without restricting the model
unnecessarily.

\subsection{Two Channels with the Same Joint Distribution}
Let $X$ take values in $\{0,1,2\}$ with distribution
$p=(1/2,1/2,0)$, and consider two channels $W$ and $V$ with output
$Y\in\{0,1\}$. A channel row $W(\cdot\mid x)$ is the output
distribution for a fixed input $x$. The table below specifies both
channels. Since the output alphabet is binary, the probability of
output $0$ is one minus the displayed probability of output $1$.
\begin{center}
\begin{tabular}{c|ccc}
$x$ & $p(x)$ & $W(1\mid x)$ & $V(1\mid x)$\\
\hline
$0$ & $1/2$ & $0$ & $0$\\
$1$ & $1/2$ & $1$ & $1$\\
$2$ & $0$   & $0$ & $1$
\end{tabular}
\end{center}
Both channels output $0$ at input $0$ and $1$ at input $1$.
They differ only at input $2$, which has probability zero under
$p$: $W$ outputs $0$ and $V$ outputs $1$.

Let $Q_W$ and $Q_V$ be the joint distributions induced by using
$p$ with $W$ and $V$, respectively. Their masses satisfy
$Q_W(x,y)=p(x)W(y\mid x)$ and
$Q_V(x,y)=p(x)V(y\mid x)$. For the displayed channels, this gives
\begin{equation}\label{eq:same-channel-joint}
 \begin{aligned}
 Q_W(x,y)&=Q_V(x,y)\\
 &=\begin{cases}
  1/2, & (x,y)\in\{(0,0),(1,1)\},\\
  0, & \text{otherwise}.
 \end{cases}
 \end{aligned}
\end{equation}
Thus the joint distributions agree even though the channels
differ. Multiplication by $p(2)=0$ removes any dependence on the
channel row at input $2$.

\subsection{Using a Theorem on the Input Support}
More generally, let $p$ be an input PMF and let $W$ and $V$ be
channels with the same input and output alphabets. Write $Q_W$
and $Q_V$ for their induced joint distributions.
LeanInfoTheory v0.3.0 proves~\cite{lit03}
\begin{equation}\label{eq:channel-support}
 \begin{split}
 Q_W=Q_V \quad\Longleftrightarrow\quad
 &W(\cdot\mid x)=V(\cdot\mid x)\\
 &\text{for every }x\in\operatorname{supp}(p),
 \end{split}
\end{equation}
where $\operatorname{supp}(p)=\{x:p(x)>0\}$. For such an $x$,
equality of the joint masses allows cancellation of $p(x)$.
When $p(x)=0$, both joint masses are zero regardless of the
channel rows. These two cases also show the converse: agreement
of the rows on the support gives equality of the joint distributions.

In Lean, \texttt{W : A $\to$ PMF B} assigns an output distribution
to every input in \texttt{A}, and \texttt{PMF.channelJoint p W}
forms the induced joint distribution.

\noindent\begin{minipage}{\columnwidth}
The following proof takes equality of the joint distributions as
the hypothesis \texttt{h} and obtains equality of the channel rows
at an input \texttt{x} in the support.
\begin{lstlisting}
import LeanInfoTheory.Probability.FiniteChannel

example {A B : Type} (p : PMF A)
    (W V : A → PMF B)
    (h : PMF.channelJoint p W =
      PMF.channelJoint p V)
    (x : A) (hx : x ∈ p.support) :
    W x = V x :=
  (PMF.channelJoint_eq_iff_eq_on_support p W V).mp
    h x hx
\end{lstlisting}
\end{minipage}

The \texttt{.mp} selects the forward implication
of~\eqref{eq:channel-support}, and \texttt{hx} is the proof that
\texttt{x} belongs to the support.
For the displayed channels, \eqref{eq:same-channel-joint}
establishes equality of the joint distributions.
The theorem therefore identifies their rows at $x=0$ and $x=1$.
It gives no conclusion at $x=2$, where the rows differ.
If $p$ has full support, equality of the joint distributions
therefore implies $W=V$ on the entire input alphabet.

This also explains what can be recovered by constructing a
conditional channel from a joint distribution. When $p(x)>0$,
dividing $Q_W(x,y)$ by $p(x)$ recovers $W(y\mid x)$. When
$p(x)=0$, the joint distribution does not determine this row.
To define a channel at every input, LeanInfoTheory supplies a
documented fallback distribution on these null inputs~\cite{lit03}.
The chosen distribution need not equal the corresponding row of
the original channel. As in Section~\ref{sec:bridges}, its
contribution vanishes when weighted by the zero input probability.

\section{Formalizing Information-Theory Papers with LeanInfoTheory}\label{sec:case-studies}

A case study shows how library results enter a longer mathematical
argument. It also provides evidence about which interfaces are used,
which proof steps require further work, and which additions would
benefit later users.

\subsection{Shannon's 1948 Paper}\label{sec:shannon-case}
We formalized selected results from both installments of Shannon's
\emph{A Mathematical Theory of Communication}~\cite{shannon} using
LeanInfoTheory v0.3.0~\cite{lit03,shannonartifact}.
Table~\ref{tab:shannon-scope} gives five examples of how the library
enters these proofs. We discuss Shannon's Theorem~11 in the worked
example below.
Section and theorem numbers follow the combined corrected edition.

\begin{table*}[!t]
\centering
\caption{Examples of reuse from LeanInfoTheory v0.3.0 in the Shannon case study}
\label{tab:shannon-scope}
\footnotesize
\begin{tabular}{@{}>{\raggedright\arraybackslash}p{0.19\textwidth}@{\hspace{0.025\textwidth}}>{\raggedright\arraybackslash}p{0.31\textwidth}@{\hspace{0.025\textwidth}}>{\raggedright\arraybackslash}p{0.45\textwidth}@{}}
\hline
\textbf{Topic and passage} & \textbf{Results from LeanInfoTheory} & \textbf{Use in the case study}\\
\hline
Equivocation\newline Sections~6 and 11--12 &
Entropy chain rule and $I(X;Y)=H(X)-H(X\mid Y)$ for random variables &
Identify equivocation with $H(X\mid Y)$ and convert both identities from nats to bits.\\\noalign{\vskip 3pt}
Fixed-mass covers\newline Section~7, Theorems~3--4 &
Typical-set concentration, size bounds, and per-word probability bounds for finite iid sources &
Show that the minimum number of words carrying mass at least $q$ grows at exponential rate $H(X)$ for each fixed $0<q<1$.\\\noalign{\vskip 3pt}
Prefix coding\newline Section~9, Theorem~9, second proof &
Rounded binary prefix lengths and bounds on the optimal expected length &
Apply the bounds to a block of length $n>0$ to obtain overhead below $1/n$ bits per symbol, even for dependent symbols.\\\noalign{\vskip 3pt}
Channel capacity\newline Section~16, Fig.~12a &
Channel mutual information as output entropy minus average row entropy, and $H(Y)\le\log|\mathcal{Y}|$ &
Compute the row entropies and exhibit two input distributions with uniform output. Both attain the one-bit capacity bound.\\\noalign{\vskip 3pt}
Binary fidelity\newline Sections~27--28 &
Fano's inequality and mutual information for a binary symmetric channel &
For a fair bit at exact mismatch probability $d$, use Fano's inequality for the lower bound and the channel with crossover probability $d$ to attain it.\\
\hline
\end{tabular}
\end{table*}

\subsubsection{A Worked Example of Library Reuse}
Consider the error criterion in Theorem~11 for a finite iid source
of entropy $H$ nats per symbol. Let $C$ be
the capacity of a finite memoryless channel in nats per use. There
is one channel use per source symbol.
Shannon asks for a small frequency of symbol errors. For example,
send a binary word unchanged over a noiseless channel and let the
decoder flip just the first bit. Its block-error probability is one
at every $n>0$, while its fraction of wrong symbols is $1/n$.

When $H<C$, the source--channel separation theorem in v0.3.0 gives
vanishing block-error probability, which bounds the expected fraction
of wrong symbols. At $H=C>0$, we use the library's source and channel
coding theorems separately. The case-study lemma
\api{exists_prefix_code_families}~\cite{shannonartifact} matches a
source code for a prefix of the word to a channel code spanning the
full block. The library's expurgation theorem gives this channel
code vanishing maximal error, so the guarantee applies even when the
source encoder produces a nonuniform message distribution.
Since the protected fraction can be arbitrarily close to one, the
minimum expected fraction of wrong symbols tends to zero with
blocklength even at $H=C>0$.

\subsubsection{Scope and Verification}
The public Lean reference lists 79 declarations across 21 case-study
modules, including 64 theorems. LeanInfoTheory v0.3.0 already supplied
many of the classical results used in these proofs, including
concentration on the typical set for finite iid sources and
source--channel separation for $H<C$~\cite{lit03}.
13 standalone examples check applications
of its formal statements, including $H=C=0$ and
$H=C>0$~\cite{shannonartifact}. The public artifact
links each result in Table~\ref{tab:shannon-scope} to its mathematical
statement and Lean source. Section~\ref{par:shannon-prefix-reuse}
follows the prefix construction into the library. Some other research
papers can require substantially more paper-specific mathematics.
For example, the
\href{https://serhatemrecoban.github.io/PerfectFunctionalRepresentationsLean/api/}{public Lean reference}
for the formalization of~\cite{pfrpaper} (the next case study)
lists 750 theorems, including those used to
put a sequence of channel-matrix operations into a standard
order~\cite{pfrartifact}.

\subsection{On Perfect Functional Representations}
We formalized results from the conference version of our ISIT~2026
paper, \emph{On Perfect Functional Representations}~\cite{pfrpaper},
using the unchanged LeanInfoTheory v0.1.0~\cite{lit01,pfrartifact}.
The artifact records the coverage and scope of each result.
We illustrate its use of the library with one proof, report the
reuse audit, and discuss a proof correction.
Section~\ref{sec:development} examines how the case study also
informed a library addition.

\subsubsection{A Worked Example of Library Reuse}
Let $X$, $Y$, and $Z$ be finite-valued random variables on a common
space with source PMF $p$. A functional representation of $(X,Y)$
requires $X$ and $Z$ to be independent and a decoder $g$ satisfying
$Y=g(X,Z)$ on the support of $p$. The representation is called
perfect when $I(Y;Z)=H(Y\mid X)$. The result we consider is
\begin{equation}\label{eq:perfect-markov}
 I(Y;Z)=H(Y\mid X)
 \quad\Longleftrightarrow\quad X\to Y\to Z,
\end{equation}
under the functional-representation assumptions. Here the
right-hand side means that $X$ and $Z$ are conditionally
independent given $Y$. Finiteness is required of the value
alphabets of $X$, $Y$, and $Z$, while the source space carrying
$p$ can be arbitrary.

The proof starts by expanding the same mutual information in two
orders:
\begin{equation}\label{eq:reuse-chain-rules}
 \begin{aligned}
 I\bigl(Z;(Y,X)\bigr)
   &=I(Z;X)+I(Z;Y\mid X)\\
   &=I(Z;Y)+I(Z;X\mid Y).
 \end{aligned}
\end{equation}
The library supplies these identities through
\api{mutualInfoOf_chain_rule_fst} and
\api{mutualInfoOf_chain_rule_snd}. The downstream proof applies
both to \texttt{p Z Y X}. It then uses symmetry and the library's
expression for conditional mutual information as a difference of
conditional entropies to obtain
\begin{equation}\label{eq:reuse-decomposition}
 \begin{aligned}
 I(Y;Z)={}&H(Y\mid X)-I(X;Z\mid Y)\\
         &-H(Y\mid X,Z)+I(X;Z).
 \end{aligned}
\end{equation}
This identity holds before imposing the representation assumptions.
The local proof also changes the order of the conditioning pair
using a helper derived from the library's invariance of entropy
under equivalences.

The assumptions now give $I(X;Z)=0$ and $H(Y\mid X,Z)=0$.
LeanInfoTheory provides the characterizations that justify both
steps: zero mutual information corresponds to independence, and
zero conditional entropy corresponds to the existence of a
deterministic decoder on support. Substituting these equalities
into~\eqref{eq:reuse-decomposition} yields
\begin{equation}\label{eq:reuse-fr-identity}
 I(Y;Z)=H(Y\mid X)-I(X;Z\mid Y).
\end{equation}
Thus perfectness is equivalent to $I(X;Z\mid Y)=0$. The library
theorem \api{condMutualInfoOf_eq_zero_iff_isMarkovChainOf}
then gives~\eqref{eq:perfect-markov}.

In this proof, the case study supplies the representation predicates
and assembles the argument. LeanInfoTheory supplies the information
measures, chain rules, symmetry, and semantic characterizations.
The worked example therefore uses both the random-variable API of
Section~\ref{sec:representing} and the semantic bridges of
Section~\ref{sec:bridges}, while keeping the decoder assumption
restricted to support as in Section~\ref{sec:support}.

\subsubsection{Measured Reuse}
The reuse audit examines the formalization at revision
\api{9e659bd}, with LeanInfoTheory pinned to v0.1.0~\cite{pfraudit}.
Its implementation modules explicitly reference 96 distinct
LeanInfoTheory declarations in 748 explicit source references.
Including tests and examples gives 105 distinct declarations and
1,385 references. The breakdown for this combined scope is
\begin{center}
\begin{tabular}{lrr}
 & \shortstack{Distinct\\declarations}
 & \shortstack{Explicit\\references}\\
\hline
Definitions   & 23  & 850\\
Abbreviations & 6   & 194\\
Theorems      & 76  & 341\\
\hline
Total         & 105 & 1,385
\end{tabular}
\end{center}
A declaration contributes once to the distinct count and once per
explicit source occurrence to the reference count. The audit uses
compiler-resolved references, including those in definitions,
theorem statements, proofs, and checked examples. The implementation
category also includes inline examples and named regression fixtures.

Imports, comments, transitive dependencies, and implicit tactic
dependencies without an explicit source-name reference are excluded.
The combined total is the union over implementation, tests, and
examples, so their distinct counts are not added.
These counts describe the breadth and repetition of direct reuse.
They do not measure development time or effort saved.

\subsubsection{A Gap in an Unpublished Proof}
Another part of the case study concerns Lemma~4 in~\cite{pfrpaper},
which describes how to reorder operations on a finite singular channel. In such a channel, the positive entries within each
column are equal. The formal statement uses a finite nonempty
input alphabet and nonzero output columns~\cite{pfrartifact}.

A pattern preserving split (PPS) replaces a column by two nonzero
proportional columns summing to the original. A value preserving
split (VPS) partitions its support into two nonempty disjoint pieces,
retaining the original entries on each piece. A pattern preserving
merge (PPM) adds columns with the same support pattern.
Lemma~4 states that any finite cascade of these operations can
be replaced by PPS operations followed by VPS operations and
then PPM operations, with the same endpoint up to relabeling of
the output columns.

During formalization, we identified a gap in an intended proof
based on repeatedly interchanging adjacent operations. This
argument had not been published. A local interchange can increase
the number of operations, so finiteness of the original cascade
alone does not establish termination of the rewriting process.
In particular, the merge--split interchange can duplicate both
operation types. Within a longer cascade, the operation sequence
can change as follows:
\[
 \begin{gathered}
 \mathrm{PPM}\;\mathrm{PPM}\;\mathrm{PPS}\\
 \rightsquigarrow
 \mathrm{PPM}\;\mathrm{PPS}\;\mathrm{PPS}\;\mathrm{PPM}\;\mathrm{PPM}.
 \end{gathered}
\]
Both sequences have two pairs in which a PPM precedes a PPS.
This count therefore cannot serve as a strictly decreasing
termination measure.

The lemma remains valid. We replaced this argument in the extended
manuscript~\cite{pfrext} with a constructive proof that is formalized. Induction along the original finite cascade
tracks how each intermediate column is assembled from pieces of
the original columns. The construction records the weights of the
copies, their support partitions, and the destination of every piece.
The recorded pieces can then be produced by proportional splits,
support splits, and merges in the required order. Recording the
destinations ensures that pieces intended for different output
symbols remain separate even when their support patterns agree.
The formal result establishes the existence of a finite ordered
cascade~\cite{pfrartifact}.

\section{Interoperability}\label{sec:interoperability}

Suppose one has already started formalizing an information-theory
paper in Lean, or has even completed the formalization, using
their own definitions. If one later wants to build on a common
library, must they start from scratch? Not necessarily. How much
of their work can be reused depends in part on how well the
library supports interoperability. \textbf{Once one shows how
the definitions in a theorem's statement correspond to those in
the library, one can reuse the existing proof.}

We designed LeanInfoTheory with this use in mind. A researcher
can connect an existing formalization to LeanInfoTheory, express
their results in the library's terms, and propose results of
broader use for inclusion in the library. To see how such a
connection works, consider two independently developed definitions
of mutual information. The Courtade--Kumar formalization computes
mutual information in bits from a table of joint masses. The
rate-distortion formalization of Yan \emph{et al.} takes a joint
PMF as input and expresses mutual information as an extended-real
KL divergence. We relate each definition to $I(Q)$, LeanInfoTheory's
mutual information in nats for a finite joint PMF $Q$. The two
equalities then let us compare the values assigned by the two
projects to the same distribution.

\subsection{Mutual Information on the Boolean Cube}
Let $X$ be uniform on $\{0,1\}^n$, let $f:\{0,1\}^n\to\{0,1\}$,
and obtain $Y$ by flipping each coordinate of $X$ independently
with probability $p\in[0,1]$. In the Courtade--Kumar
formalization~\cite{ckpaper,ck}, the function \api{jointMass}
gives $\Pr\{f(X)=b,Y=y\}$ for each pair $(b,y)$. We write
$I_{\rm CK}(f,p)$ for the mutual information computed from
these masses.

To use the joint-distribution API of Section~\ref{sec:representing},
we construct a PMF $Q_{f,p}$ with exactly these masses. Each
entry is nonnegative. For each input $x$, only the row $b=f(x)$
contributes, and the conditional probabilities of the noisy
outputs $y$ sum to one. Averaging over $x$ gives total mass one.
The marginals of $Q_{f,p}$ are thus the row and column sums
used in the original entropy formula. Writing both definitions as finite entropy sums then gives
\begin{equation}\label{eq:interop-ck}
 I_{\rm CK}(f,p)=\frac{I(Q_{f,p})}{\ln 2}.
\end{equation}
This identity holds for every $f$, including constant functions,
in every dimension $n\geq0$ and throughout $0\leq p\leq1$.

\subsection{Mutual Information in the Rate-Distortion Objective}
Yan \emph{et al.} define mutual information for a joint PMF $Q$
on finite alphabets by $D(Q\Vert Q_X\otimes Q_Y)$~\cite{yanrd,rd}.
We denote this quantity by $I_{\rm RD}(Q)$. For a fixed source
distribution, it is the objective minimized over test channels
that satisfy the distortion constraint. Both projects use natural logarithms. Here the difference
is that KL divergence takes values in $[0,\infty]$, whereas $I(Q)$
is real. For $t\geq0$, write $\operatorname{ofReal}(t)$ for $t$
viewed as an element of $[0,\infty]$. The bridge states that
\begin{equation}\label{eq:interop-rd}
 I_{\rm RD}(Q)=\operatorname{ofReal}\bigl(I(Q)\bigr).
\end{equation}

We proved~\eqref{eq:interop-rd} in two ways. LeanInfoTheory's
KL identity expresses $I(Q)$ by applying \texttt{toReal} to
the divergence. To recover the divergence by applying
\texttt{ofReal}, we must show that it is finite. If $Q(x,y)>0$,
then $Q_X(x)Q_Y(y)>0$. On finite alphabets this support
inclusion makes the divergence finite, even when some marginal
probabilities vanish.

The second proof uses the authors' own KL--entropy theorem.
Its right-hand side is \api{ENNReal.ofReal} applied to
$H(Q_X)+H(Q_Y)-H(Q)$. Their entropy expression and
LeanInfoTheory's \api{mutualInfo} unfold to the same finite
sums. Consequently, with \texttt{q} denoting $Q$, Lean accepts
the authors' theorem directly as a proof of~\eqref{eq:interop-rd}.
\begin{lstlisting}[basicstyle=\ttfamily\scriptsize]
by
  classical
  exact _root_.mutual_information_eq_ofReal_entropy q
\end{lstlisting}
For a source distribution $P$ and a test channel $W$, the two
projects also construct the same joint PMF, with mass
$P(x)W(y\mid x)$ at $(x,y)$. In Lean the equality between
\texttt{induced\_joint P W} and \texttt{PMF.channelJoint P W}
is proved by \texttt{rfl}. Thus~\eqref{eq:interop-rd} rewrites
the objective for each choice of $W$.

\subsection{Comparing the Two Projects on One Distribution}
The rate-distortion identity holds for every finite joint PMF,
so we may take $Q=Q_{f,p}$. Applying~\eqref{eq:interop-rd} and
then~\eqref{eq:interop-ck}, the Lean proof gives
\begin{equation}\label{eq:interop-combined}
 I_{\rm RD}(Q_{f,p})
   =\operatorname{ofReal}\bigl((\ln 2)\,I_{\rm CK}(f,p)\bigr).
\end{equation}
For example, the Courtade--Kumar bound in its original units is
$I_{\rm CK}(f,p)\leq 1-h_2(p)$, where $h_2$ is binary entropy
in bits~\cite{ckpaper,ck}. Since $\ln 2>0$ and
$\operatorname{ofReal}$ is monotone, \eqref{eq:interop-combined}
translates that bound into
\[
 I_{\rm RD}(Q_{f,p})
 \leq \operatorname{ofReal}\bigl((\ln 2)(1-h_2(p))\bigr).
\]
At $p=1/2$, for instance, $h_2(p)=1$ and the bound gives
$I_{\rm RD}(Q_{f,1/2})=0$ for every $f$.

We checked both bridges with LeanInfoTheory v0.3.0~\cite{lit03}
and Lean~4.33.1. We imported the unmodified Courtade--Kumar
module \api{GeneralCK.Statement} at revision \api{2c59c3d}~\cite{ck}.
For Yan \emph{et al.} (revision \api{6ebee5b}~\cite{rd}), the
direct KL proof uses six original definitions. To apply their
own theorem, we compiled lines~1--1735 of the original file.
The full file targets Lean~4.28.0. On Lean~4.33.1 the first
tactic failure occurs at line~1760, in a later proof about
expected distortion. The
\href{https://github.com/serhatemrecoban/LeanInfoTheory-Interoperability/tree/59142465c506930153d9ce02d597b90cbe53a978}{source package}
includes both experiments and their
\href{https://github.com/serhatemrecoban/LeanInfoTheory-Interoperability/blob/59142465c506930153d9ce02d597b90cbe53a978/VERIFICATION.txt}{verification record}.

\section{Developing LeanInfoTheory through Use}\label{sec:development}

The boundaries of a reusable library depend on the proofs that
people try to write with it. Our initial choices reflect which
results we expect to be useful. Case studies let us examine those
choices in actual arguments: they show where an existing interface
fits, where a local helper is needed, and which assumptions a
reusable theorem should expose. The two case studies in
Section~\ref{sec:case-studies} illustrate this process.

\subsection{From a Local Proof to a Library Theorem}
In the canonical-representation construction for our ISIT~2026
paper~\cite{pfrpaper}, an auxiliary variable $Z$ is replaced by the
random function $F$ defined by
\[
 F(x)=g(x,Z).
\]
Here $g$ is the decoder of a functional representation.
Writing $f(z)$ for the function $x\mapsto g(x,z)$ gives $F=f(Z)$.
Since the representation requires $X$ and $Z$ to be independent,
we need
\begin{equation}\label{eq:independence-postprocessing}
 X\perp Z \quad\Longrightarrow\quad X\perp f(Z).
\end{equation}
Distinct auxiliary values can define the same decoding function,
so $f$ need not be injective.

The case study proved a local lemma for this step using
LeanInfoTheory v0.1.0's distribution and independence
interfaces~\cite{pfrartifact}. The argument can be seen directly
at the level of distributions. Let $T(x,z)=(x,f(z))$ and write
$T_*Q$ for the pushforward of a distribution $Q$ under $T$.
Independence gives $P_{XZ}=P_X\otimes P_Z$, and hence
\[
 \begin{aligned}
 P_{X,f(Z)}
   &=T_*P_{XZ}\\
   &=T_*(P_X\otimes P_Z)\\
   &=P_X\otimes P_{f(Z)}.
 \end{aligned}
\]
This proves~\eqref{eq:independence-postprocessing}. In Lean,
the proof applies \texttt{PMF.map} to the equality expressing
independence and simplifies the resulting maps and products.

This use informed the addition of
\api{LeanInfoTheory.Shannon.isIndependentOf_comp_right}
to the reusable API in v0.2.0~\cite{lit02}. Within the PMF
interface, its source and value types can be arbitrary, and it
requires no finiteness assumptions and allows arbitrary
deterministic maps, including noninjective maps. It also imposes
no full-support assumption. The result
packages a familiar mathematical argument into a theorem that a
later proof can apply directly. The case study itself retains its
unchanged v0.1.0 dependency.

\subsection{Choosing What Belongs in the Library}
The independence theorem refers only to random variables and a
deterministic map. Its statement and proof do not depend on
perfectness, canonical representations, or channel-matrix
operations. The same statement can therefore be used in other
arguments involving deterministic processing. The particular map
$z\mapsto[x\mapsto g(x,z)]$ and the proof that it produces the
desired representation remain in the case study.

This distinction helps determine the scope of an addition.
A local helper is a candidate for the library when its mathematical
statement applies beyond the originating paper and fits the
existing definitions. The downstream use also helps determine
the assumptions: the map required here can identify distinct
auxiliary values. The PMF pushforward argument supplies this
generality without additional probability structures.

A request from a case study can also concern how an existing
result is found or applied. Before adding a theorem, we check the
dependency version used by the case study, the current library,
and mathlib. The appropriate response may be a clearer explanation
of an import, better documentation of an existing result, or a
statement that matches the intended application more directly.
The project's downstream-feedback record distinguishes these
possibilities and records the response to the independence
example~\cite{lit02}.

\phantomsection\label{par:shannon-prefix-reuse}%
The Shannon case study showed how to transmit a
prefix of the source word reliably when source entropy and channel
capacity are equal and positive. We later generalized this construction in
LeanInfoTheory and used the resulting theorem to determine the minimum
attainable equivocation above capacity~\cite{litshannon}.

\subsection{Learning from Further Case Studies}
If several formalizations reconstruct the same argument,
their local proofs provide evidence for a shared theorem. If users
repeatedly struggle to locate an existing result, that points to
its presentation or discoverability. Comparing applications also
helps distinguish essential hypotheses from assumptions imposed
only by one proof or representation.

The reuse counts for the formalization of~\cite{pfrpaper}
in Section~\ref{sec:case-studies} provide one
view of how a particular project uses the library. A declaration
used once can supply a substantial mathematical step, while a
frequently referenced definition may be part of many theorem
statements. To assess an interface, we therefore also need to
examine what it enables and what work remains with the user.
Limited use across a growing range of applications can motivate
reconsidering an interface, but a count alone does not establish
that it is unnecessary.

Our longer-term aim is for information theorists to help make
these decisions through their own formalizations. Useful feedback
can begin with a mathematical statement, its assumptions, the
library version used, and the proof step for which it is needed.
The independence example demonstrates one completed transfer
from a downstream case study into a later library release. A broader collaboratively
maintained library remains the goal that further uses and
contributions should help shape.

\section{Current Coverage}\label{sec:coverage}

LeanInfoTheory currently supports finite discrete information theory,
and its \textbf{mathematical coverage continues to grow}.
The coverage reported here is for LeanInfoTheory v0.3.0,
released on 26 November 2026~\cite{lit03}. It provides 918 supported declarations in
77 modules and retains the supported APIs of the earlier releases.
Entropy and mutual information are real-valued and measured in
nats unless an explicit conversion is made. A reader who knows a
result by its mathematical statement can use the
\href{https://serhatemrecoban.github.io/LeanInfoTheory-Blueprint/v0.3.0/}{online blueprint}
to find its Lean name. Each entry links to the formal statement
in the \href{https://serhatemrecoban.github.io/LeanInfoTheory-API-v0.3.0/v0.3.0/}{versioned API reference}
and to the corresponding Lean source. For example, the blueprint's
\href{https://serhatemrecoban.github.io/LeanInfoTheory-Blueprint/v0.3.0/finite-testing.html}{treatment of the finite Neyman--Pearson theorem}
explains how a threshold test attains the prescribed size and why
it has maximum power among tests within that size budget.

\subsection{Shared Mathematical Foundations}
The following table groups reusable definitions and results by
the tasks they support. The coding and testing results built
on these foundations are described below.
\begin{center}
\setlength{\tabcolsep}{4pt}
\renewcommand{\arraystretch}{1.15}
\begin{tabular}{@{}>{\raggedright\arraybackslash}p{0.27\columnwidth}p{0.67\columnwidth}@{}}
\textbf{Area} & \textbf{Representative results}\\
\hline
Distributions and channels &
Joint and marginal distributions, channel composition,
support-sensitive recovery, independent products, iid blocks,
and product and memoryless channels.\\[3pt]
Information measures &
Entropy, conditional entropy, mutual information and conditional
mutual information, with random-variable forms, chain rules,
symmetry, entropy bounds, deterministic data processing, and
Fano inequalities.\\[3pt]
Semantic characterizations &
KL expressions, independence, conditional independence, Markov
chains, channel data processing, and sufficient-statistic and
recovery characterizations.\\[3pt]
Quantitative bounds &
Total variation, maximal coupling, Pinsker's inequality, and
finite-alphabet continuity bounds for entropy and information.\\
\end{tabular}
\end{center}

\subsection{Coding, Testing, and Asymptotic Results}
For fixed-length coding of a finite iid source, the library
identifies entropy as the infimum of achievable rates with
vanishing block error. The development includes finite code
bounds, the weak AEP and typical sets, achievability above
entropy, and a strong converse below entropy.

For finite discrete memoryless channels with nonempty input
alphabet, v0.3.0 includes both achievability and weak converses.
One-shot threshold bounds construct deterministic codes with
a bound on uniform-message average error. Normalized iid information density converges in probability
to single-use mutual information.
Together, the direct and converse results identify information
capacity as the least upper bound of rates achievable with
vanishing uniform-message average error, including when capacity
is zero. Expurgation converts such code families into families
with vanishing maximal error and an asymptotically negligible
rate loss. The library also provides attainment of information
capacity, product-capacity additivity, and standard
finite-channel calculations.

The lossless source--channel separation results use one channel
use per source symbol. For a finite iid source and a finite
memoryless channel, $H(p)<C(W)$ is sufficient for vanishing
block reconstruction error, while vanishing error implies
$H(p)\leq C(W)$.

For binary prefix coding, the minimum expected length among
codes on the source support is attained. For an iid block of
positive length $n$, its optimum per symbol is at least
$H_2(p)$ and strictly less than $H_2(p)+1/n$, where $H_2$
denotes entropy in bits.

For finite simple-hypothesis testing, the library constructs
optimal randomized tests. At every prescribed size in $[0,1]$,
a likelihood-threshold test attains that size and maximizes
power among tests within the size budget. The minimum sum
of the two error probabilities is $1-\operatorname{TV}(P,Q)$,
and the minimum average error for equally likely hypotheses
is half this quantity; both minima are attained.

The method-of-types development provides symbol counts,
empirical distributions, exact type-class cardinalities,
entropy bounds on class size, and iid word and class
probabilities. At positive blocklength, its real-valued KL
formulas and bounds require the empirical support to be
contained in the prior support. A type containing a symbol
of zero prior probability has zero class probability and
infinite canonical KL divergence.

LeanInfoTheory's coverage has continued to grow
since v0.3.0, and we expect future releases to cover a substantially
broader range of information-theoretic problems. One addition from
the Shannon case study is a theorem on reliable transmission of a source prefix
(Section~\ref{par:shannon-prefix-reuse}).

\subsection{Coverage Guided by Use}
\textbf{Formalizing a textbook or paper and incorporating its
entire development into a shared library are different goals.}
A complete formalization can remain a separate project that
uses LeanInfoTheory. Its reusable definitions and theorems
can be proposed for the library, while specialized
constructions and local proof machinery remain with the
application. Moving all of that material upstream would
expand the maintained API and its dependencies even when
other users gain little from the additions. Mathlib's
attention to library integration, maintenance, and import
requirements offers a useful precedent~\cite{mathlibscope}.

\textbf{Reusability, clear interfaces, and maintainability
should guide the growth of coverage.} As discussed in
Section~\ref{sec:development}, actual use helps assess these
criteria. A recurring local argument can motivate a shared
theorem, while difficulty applying an existing result can
reveal an inconvenient statement, an unnecessary assumption,
or a documentation gap. Important research results and
substantial textbook developments can belong in the library
when their integration serves such needs; the criterion is
their role in the shared foundation, rather than their source
or length alone.

Further case studies and contributions can therefore improve
both the range of available mathematics and the quality of
its interfaces. Our current selection reflects expected use,
and later applications should help us revise that judgment.
The aim is a growing foundation whose results are easy to
understand, find, and reuse.

\section{Conclusion}\label{sec:conclusion}

LeanInfoTheory provides a reusable foundation for finite discrete
information theory in Lean. Its interfaces let researchers work
with distributions or random variables, move between equivalent
formulations, and apply results with explicit support conditions.
These shared definitions and theorems reduce the need to rebuild
information-theoretic foundations for each paper. They also let
readers reuse part of their review of the intended mathematics,
while the paper-specific statements, assumptions, and applications
still require scrutiny.

Our aim is to help establish a community library whose scope and
interfaces improve through use. The two interoperability studies illustrate how existing projects
can retain their own definitions and still share results through a
common library.
Further formalizations can identify
useful additions and reveal where existing results should be
refined. \textbf{Growth should be guided by reusable mathematics,
clear interfaces, and maintainability.} LeanInfoTheory is intended
as a starting point for this effort, whether the eventual community
library develops within this project or takes a separate form.

\section*{Generative AI Usage Statement}
We used OpenAI Codex and ChatGPT extensively in developing
LeanInfoTheory, including to write Lean proofs~\cite{lit03}.
We also used Codex to draft and revise this manuscript.
We take responsibility for the mathematical statements, their
interpretation, and the final text.


\begin{thebibliography}{99}
\bibitem{shannon}
C.~E. Shannon, ``A mathematical theory of communication,''
\emph{Bell System Technical Journal}, vol.~27, pp.~379--423 and
623--656, 1948.
\href{https://doi.org/10.1002/j.1538-7305.1948.tb01338.x}{July installment}.
\href{https://doi.org/10.1002/j.1538-7305.1948.tb00917.x}{October installment}.

\bibitem{pfrpaper}
S.~E. Coban, Y.~Y. Shkel, and E.~Telatar, ``On perfect functional
representations,'' in \emph{Proc. IEEE International Symposium on
Information Theory}, 2026.
\href{https://doi.org/10.1109/ISIT62367.2026.11653684}{Conference paper}.

\bibitem{mathlib}
The mathlib Community, ``The Lean mathematical library,'' in
\emph{Proc. 9th ACM SIGPLAN Int. Conf. Certified Programs and Proofs},
2020.
\href{https://doi.org/10.1145/3372885.3373824}{Conference paper}.

\bibitem{lit03}
S.~E. Coban, \emph{LeanInfoTheory}, release v0.3.0,
Nov.~26, 2026.
\href{https://doi.org/10.5281/zenodo.24563089}{Archived release}.
\href{https://github.com/serhatemrecoban/LeanInfoTheory/tree/v0.3.0}{Tagged source and README}.
\href{https://serhatemrecoban.github.io/LeanInfoTheory-API-v0.3.0/v0.3.0/}{Versioned API reference}.

\bibitem{yanrd}
F.~Yan, R.~Dong, R.~Shi, D.~Wang, and K.~W. Shum, ``Aligning information
theory and formal verification: A Lean formalization of rate-distortion
theory,'' arXiv:2610.22404, 2026.
\href{https://arxiv.org/abs/2610.22404}{Preprint}.

\bibitem{shannonartifact}
S.~E. Coban, \emph{Shannon1948Lean}, proof revision
\api{f982a8e}, 2026.
\href{https://github.com/serhatemrecoban/Shannon1948Lean/tree/f982a8ec49526551bb9ae4bb69ca420ef724174d}{Formalization}.
\href{https://serhatemrecoban.github.io/Shannon1948Lean/results.html}{Results and source passages}.
\href{https://serhatemrecoban.github.io/Shannon1948Lean/reproduce.html}{Reproduction instructions}.

\bibitem{litshannon}
S.~E. Coban, \emph{LeanInfoTheory}, development revision
\api{98517f7}, Nov.~30, 2026.
\href{https://github.com/serhatemrecoban/LeanInfoTheory/blob/98517f7292e824f89a8ea42f19ba5105c068b9c7/docs/handoffs/shannon-1948-upstream.md}{Results contributed from the Shannon case study}.
\href{https://github.com/serhatemrecoban/LeanInfoTheory/blob/98517f7292e824f89a8ea42f19ba5105c068b9c7/LeanInfoTheory/Shannon/SourceChannelPrefix.lean}{Prefix theorem}.
\href{https://github.com/serhatemrecoban/LeanInfoTheory/blob/98517f7292e824f89a8ea42f19ba5105c068b9c7/LeanInfoTheory/Shannon/SourceChannelEquivocation.lean}{Equivocation proof}.

\bibitem{lit01}
S.~E. Coban, \emph{LeanInfoTheory}, release v0.1.0, 2026.
\href{https://doi.org/10.5281/zenodo.22229599}{Archived release}.
\href{https://github.com/serhatemrecoban/LeanInfoTheory/tree/v0.1.0}{Tagged source}.

\bibitem{pfrartifact}
S.~E. Coban, \emph{PerfectFunctionalRepresentationsLean},
revision \api{9e659bd}, 2026.
\href{https://github.com/serhatemrecoban/PerfectFunctionalRepresentationsLean/blob/9e659bdce7260cb15a99ca2c20a564f906bd2bcf/PerfectFunctionalRepresentations/Semantics/Canonical.lean#L161-L190}{Channel recovery}.
\href{https://github.com/serhatemrecoban/PerfectFunctionalRepresentationsLean/blob/9e659bdce7260cb15a99ca2c20a564f906bd2bcf/PerfectFunctionalRepresentations/Semantics/Canonical.lean#L263-L316}{Information preservation and canonical replacement}.
\href{https://github.com/serhatemrecoban/PerfectFunctionalRepresentationsLean/blob/9e659bdce7260cb15a99ca2c20a564f906bd2bcf/PerfectFunctionalRepresentations/Semantics/FunctionalRepresentation.lean#L153-L224}{Functional-representation identities}.
\href{https://github.com/serhatemrecoban/PerfectFunctionalRepresentationsLean/blob/9e659bdce7260cb15a99ca2c20a564f906bd2bcf/PerfectFunctionalRepresentations/Matrix/OperationFactorization.lean#L2058-L2071}{Finite-cascade normalization}.
\href{https://github.com/serhatemrecoban/PerfectFunctionalRepresentationsLean/blob/9e659bdce7260cb15a99ca2c20a564f906bd2bcf/docs/pfr-c16-coverage-audit.md}{Coverage ledger}.

\bibitem{lit02}
S.~E. Coban, \emph{LeanInfoTheory}, release v0.2.0, 2026.
\href{https://doi.org/10.5281/zenodo.23973538}{Archived release}.
\href{https://github.com/serhatemrecoban/LeanInfoTheory/tree/v0.2.0}{Tagged source and README}.
\href{https://github.com/serhatemrecoban/LeanInfoTheory/blob/v0.2.0/docs/downstream-api-feedback.md#L123-L146}{Downstream feedback and response}.

\bibitem{mathlibscope}
The mathlib Community, contribution and review guidance, accessed
Nov.~25, 2026.
\href{https://leanprover-community.github.io/contribute/index.html}{Contributing to mathlib}.
\href{https://mathlib.org/contribute/pr-review.html}{Pull request review guide}.

\bibitem{infotheo}
R.~Affeldt, M.~Hagiwara, and J.~S\'enizergues, ``Formalization of
Shannon's theorems,'' \emph{Journal of Automated Reasoning}, vol.~53,
no.~1, pp.~63--103, 2014.
\href{https://doi.org/10.1007/s10817-013-9298-1}{Journal article}.
\href{https://github.com/affeldt-aist/infotheo}{Infotheo library}.
\href{https://staff.aist.go.jp/reynald.affeldt/documents/shannon_theorems.pdf}{Author manuscript}.

\bibitem{leanecosystem}
S.~Ullrich, ``Theorem proving in industry with Lean,''
Dutch Formal Methods Day, June~4, 2026.
\href{https://lean-lang.org/presentations/20260604_DFMD/}{Presentation}.

\bibitem{navierstokes}
OpenAI, ``On the Navier--Stokes Millennium Prize Problem,''
Sept.~8, 2026.
\href{https://openai.com/index/navier-stokes-solution/}{Research announcement and paper}.
\href{https://github.com/openai/NavierStokesAndEuler}{Lean formalization}.

\bibitem{alpogerh}
L.~Alp\"oge, [Announcement of a Lean proof of the Riemann
hypothesis], online note, Nov.~20, 2026.
\href{https://alpo.ge/remark.pdf}{Author's note and Lean source archives}.

\bibitem{riemannlean}
Lean FRO and Mathlib Initiative, ``Lean verification of the
Riemann Hypothesis,'' joint statement, Nov.~21, 2026.
\href{https://leanprover-community.github.io/blog/posts/riemann-hypothesis/}{Verification report}.

\bibitem{entropicpfr}
\emph{The Polynomial Freiman--Ruzsa Conjecture}, Lean~4
formalization.
\href{https://teorth.github.io/pfr/}{Project and proof blueprint}.

\bibitem{ckpaper}
Z.~Chen, A.~Gohari, A.~Javanmard, H.~Lin, V.~Mirrokni, C.~Nair,
and D.~P. Woodruff, ``A proof of the most informative Boolean
function conjecture,'' arXiv:2609.24931, 2026.
\href{https://arxiv.org/abs/2609.24931v2}{Preprint}.

\bibitem{ck}
\emph{General Courtade--Kumar Lean}, revision \api{68cd46b}.
\href{https://github.com/dpwoodru/general-courtade-kumar-lean/blob/68cd46b433a1003f06a5c3ee39df2af1a4a314e1/GeneralCK/Statement.lean#L12-L41}{Joint distribution and information measure}.
\href{https://github.com/dpwoodru/general-courtade-kumar-lean/blob/68cd46b433a1003f06a5c3ee39df2af1a4a314e1/CKRoute/Final.lean#L29-L48}{Final theorem}.
\href{https://github.com/dpwoodru/general-courtade-kumar-lean/blob/68cd46b433a1003f06a5c3ee39df2af1a4a314e1/GeneralCK/Distribution.lean#L23-L42}{Nonnegativity and normalization}.
\href{https://github.com/dpwoodru/general-courtade-kumar-lean/blob/68cd46b433a1003f06a5c3ee39df2af1a4a314e1/GeneralCK/InformationIdentity.lean#L135-L139}{Half-noise identity}.
\href{https://github.com/dpwoodru/general-courtade-kumar-lean/blob/2c59c3d9fa660e214af7f8372f4130d48c0b403a/GeneralCK/Statement.lean}{Statement module used in Section~VII (revision \api{2c59c3d})}.

\bibitem{rd}
\emph{Rate Distortion Lean 4}, revision \api{6ebee5b}.
\href{https://github.com/fubinyan/rate_distortion_lean4/blob/6ebee5bca945015ec2964ea94148e6de3857959d/RateDistortion.lean#L738-L751}{Mutual information definitions}.
\href{https://github.com/fubinyan/rate_distortion_lean4/blob/6ebee5bca945015ec2964ea94148e6de3857959d/RateDistortion.lean#L1729-L1736}{Entropy identity}.
\href{https://github.com/fubinyan/rate_distortion_lean4/blob/6ebee5bca945015ec2964ea94148e6de3857959d/RateDistortion.lean#L1801-L1807}{Feasible-channel bound}.
\href{https://github.com/fubinyan/rate_distortion_lean4/blob/6ebee5bca945015ec2964ea94148e6de3857959d/RateDistortion.lean#L6205-L6223}{Direct and converse coding theorems}.

\bibitem{pfraudit}
S.~E. Coban, ``LeanInfoTheory reuse in
PerfectFunctionalRepresentationsLean,'' audit of source revision
\api{9e659bd}, 2026.
\href{https://github.com/serhatemrecoban/PerfectFunctionalRepresentationsLean/blob/ceef8793673697cce0a4a1862d30ab0d77fb6dd5/output/reuse-audit/leaninfotheory-pfr-reuse-list.txt}{Counts and methodology}.
\href{https://github.com/serhatemrecoban/PerfectFunctionalRepresentationsLean/blob/ceef8793673697cce0a4a1862d30ab0d77fb6dd5/output/reuse-audit/leaninfotheory-pfr-reuse-evidence.json}{Compiler-resolved evidence}.

\bibitem{pfrext}
S.~E. Coban, Y.~Y. Shkel, and E.~Telatar, ``Structure and complexity
of perfect functional representations,'' extended manuscript,
2026.
\end{thebibliography}
\end{document}